\documentclass[10pt,conference]{IEEEtran}
\IEEEoverridecommandlockouts

\usepackage[
    hidelinks,
    bookmarks=false
]{hyperref}
\usepackage{cite}
\usepackage{amsmath,amssymb,amsfonts}
\usepackage{textcomp}
\usepackage[table]{xcolor}
\usepackage{multirow}
\usepackage{graphicx}
\usepackage{url}
\usepackage{booktabs}
\usepackage{xspace}
\usepackage{microtype}
\usepackage{caption}
\newcommand{\lispa}{{LISPA}\xspace}

\usepackage{eso-pic}
\newcommand{\arxivnotice}{%
  \AddToShipoutPictureFG*{%
    \AtPageLowerLeft{%
      \raisebox{0.45in}{\makebox[\paperwidth]{\parbox{\textwidth}{\centering\footnotesize
        This is the authors' accepted manuscript of a paper accepted at the
        49th IEEE/ACM International Conference on Software Engineering (ICSE 2027).}}}}}%
}

\newcommand{\rqbox}[1]{\par\smallskip\noindent\fcolorbox{gray}{gray!10}{\parbox{0.92\columnwidth}{#1}}\par\smallskip}

\begin{document}

\title{\lispa: LLM-Informed Soft Prior for Full-Space Compiler Autotuning}

\author{
\IEEEauthorblockN{Tingyu Ye}
\IEEEauthorblockA{\textit{RMIT University} \\
Melbourne, Victoria, Australia \\
s4068555@student.rmit.edu.au}
\and
\IEEEauthorblockN{Huong Ha}
\IEEEauthorblockA{\textit{RMIT University} \\
Melbourne, Victoria, Australia \\
huong.ha@rmit.edu.au}
\and
\IEEEauthorblockN{Hongyu Zhang}
\IEEEauthorblockA{\textit{Chongqing University} \\
Chongqing, China \\
hyzhang@cqu.edu.cn}
\and
\IEEEauthorblockN{Xiuzhen Zhang}
\IEEEauthorblockA{\textit{RMIT University} \\
Melbourne, Victoria, Australia \\
xiuzhen.zhang@rmit.edu.au}
}

\maketitle
\arxivnotice

\begin{abstract}

Modern compilers expose hundreds of optimization flags to tune the runtime performance of compiled programs, making manual identification of high-performing optimization sequences infeasible. As the number of flags grows, existing compiler autotuning methods increasingly struggle due to the exponential growth of the search space.  Most existing approaches follow a \textit{prune-then-explore} paradigm, where impactful-flag knowledge is used as a hard constraint to reduce the search space before optimization. However, such pruning is brittle: inaccurate flag identification can exclude promising regions, and reduced-subspace search can miss high-order interactions involving flags that appear individually unimportant. We propose \lispa, an LLM-informed soft-prior framework for full-space compiler autotuning. Instead of restricting optimization to a reduced subspace, \lispa treats impactful-flag knowledge as a \textit{soft prior}: it guides early exploration toward promising regions while keeping all flags in the search. \lispa realizes this idea through three tightly coupled components: a three-stage LLM-based analyzer that infers per-program impactful flags from compiler documentation and source code, an impactful-flag-guided bin-formation and warm-starting strategy that prioritizes promising regions and exposes high-order flag interactions, and Bounce, a high-dimensional Bayesian optimization algorithm, for efficient coarse-to-fine search over the full flag space. Experiments on GCC 12.2.0, GCC 11.4.0, and LLVM 18.1.8 across two widely used benchmarks, cBench and PolyBench, show that \lispa consistently outperforms state-of-the-art methods.

\end{abstract}


\section{INTRODUCTION} \label{sec:intro}

Compilers  (e.g., GCC and LLVM) transform high-level programming languages into low-level machine code \cite{hall2009compiler, padua1986advanced, schneck1973survey}. A typical modern compiler supports hundreds of optimization flags that control various code transformation and generation strategies \cite{chen2020survey, gcc-manual-12.2}.
Different flag settings (i.e., enabling or disabling) can lead to substantially different runtime performance of the compiled program. Although common compilers provide default optimization levels (e.g., \texttt{-O1}, \texttt{-O2}, and \texttt{-O3}), with each enabling a predefined set of flags to achieve a general optimization goal, there is no guarantee that these default settings will yield optimal runtime performance for any given program, due to the differences in program characteristics\mbox{\cite{chen2012deconstructing,almagor2004finding,ashouri2017selecting}}. It is therefore important to customize the optimization flags for each specific program to achieve the desired runtime performance \cite{ashouri2018survey,zhu2023compiler,chen2021efficient}.

Given the large number of optimization flags available in modern compilers, the space of possible flag settings grows exponentially, making it impractical to manually identify a \textit{desired optimization sequence} (i.e., a desired optimization flag setting \cite{chen2021efficient}) for a specific program. In the literature, researchers have proposed various compiler autotuning (CA) approaches that automatically search for a desired optimization sequence. CA research typically focuses on two problems: flag selection (i.e., identifying an appropriate set of optimization flags to enable) \cite{chen2021efficient, zhu2023compiler, zhu2025pdcat}, and phase ordering (i.e., determining an appropriate order of applying the flags) \cite{ashouri2017micomp,pan2025synergy}. In this paper, following \cite{chen2021efficient,zhu2023compiler}, we study the former.

 Earlier CA methods explored the optimization space using search strategies such as genetic algorithms~\cite{hoste2008cole,garciarena2016evolutionary} and reinforcement learning~\cite{coons2008feature}, often assisted by predictive models~\cite{ashouri2014bayesian, agakov2006using, park2013predictive} to reduce costly runtime evaluations. However, as modern compilers expose increasingly many optimization flags, the search space grows exponentially, making full-space exploration impractical. Recent CA approaches therefore adopt a \textit{prune-then-explore} strategy: they first identify \textit{impactful flags}, i.e., flags likely to affect runtime performance, and then search within the induced subspace. BOCA~\cite{chen2021efficient} uses Random Forest Gini importance to select impactful flags and applies Bayesian optimization in the reduced subspace, while randomly assigning the remaining flags. CFSCA~\cite{zhu2023compiler} further incorporates predefined flag--structure correspondences from program structure and compiler documentation, refines the candidates via statistical analysis, and searches the reduced subspace with partial randomization over the remaining flags. PDCAT~\cite{zhu2025pdcat} constructs a reduced search space by extracting constraints between optimization flags from compiler documentation using rule-based pattern matching and prioritizing higher-preference flags during the search. It also pre-trains a Bayesian model on historical optimization data to initialize the search for new programs, making it closer to a transfer-learning-based approach.

However, these prune-then-explore approaches have several limitations. First, impactful-flag identification can be unreliable. Rule-based heuristics may be too coarse to capture program-specific effects, while data-driven models are often limited by the small number of evaluated flag combinations in high-dimensional spaces. Second, because reduced-subspace search depends on the identified impactful flags, erroneous omissions can prematurely exclude promising regions of the optimization space. Third, existing methods usually assess flags mainly by their individual effects, which may overlook high-order interactions among flags.

\looseness=-1
To address these limitations, we propose \textbf{\lispa}, an \textbf{L}LM-\textbf{I}nformed \textbf{S}oft-\textbf{P}rior framework for full-space compiler \textbf{A}utotuning. \lispa departs from the dominant \emph{prune-then-explore} paradigm by using impactful-flag knowledge to \emph{guide} the search rather than \emph{restrict} it. Instead of using the LLM-inferred impactful flags to prune the search space, \lispa treats them as a \textit{soft prior} over the full flag space. That is, it steers early exploration toward promising regions, but no flag is removed from consideration, allowing initially overlooked regions to remain reachable during subsequent full-space search. \lispa realizes this idea through three components. First, it uses an LLM-based analyzer, guided by carefully designed prompts, to integrate compiler domain knowledge with program-specific structural features and infer per-program impactful flags. Second, it incorporates these inferred impactful flags as a soft prior through two mechanisms: regrouping them into bins (bin formation) and constructing a proportion of initial samples with a warm-starting strategy, enabling guided search without constraining it. Third, \lispa incorporates Bounce~\cite{papenmeier2023bounce}, a high-dimensional Bayesian optimization algorithm, to perform principled coarse-to-fine search over the full flag space. By combining LLM-informed prior guidance with full-space search, \lispa balances exploitation and exploration to discover higher-performing optimization sequences for modern compilers with large flag spaces.

To evaluate the effectiveness of \lispa, we conduct extensive experiments across three compiler versions, namely GCC 12.2.0, GCC 11.4.0, and LLVM 18.1.8, on two established public benchmarks, cBench~\cite{cbench2020} and PolyBench~\cite{polybench2022}. The results show that \lispa consistently outperforms state-of-the-art baselines, with most of its improvements statistically significant. For instance, on GCC 12.2.0, it achieves the best performance on $73\% (22/30)$ of the benchmark programs at 6000s and
significantly outperforms each baseline on at least $21/30$ of the programs. We further conduct ablation studies, visual analyses, and case studies to explain the contribution and mechanism of each component.

In summary, this paper makes the following contributions:

\begin{itemize}
\setlength{\topsep}{0pt}
\setlength{\partopsep}{0pt}
\setlength{\itemsep}{2pt}
\setlength{\parskip}{0pt}
\setlength{\parsep}{0pt}

\item We propose \textbf{\lispa}, an LLM-informed soft-prior framework for compiler flag autotuning. Unlike prior \emph{prune-then-explore} methods, \lispa keeps the full flag space searchable while using impactful-flag knowledge to guide efficient exploration. To the best of our knowledge, \lispa is the first efficient full-space formulation for compiler flag autotuning.

\item We instantiate \lispa with three tightly coupled components: an LLM-based analyzer that integrates compiler documentation with per-program source code analysis, an impactful-flag-based bin-formation and warm-starting strategy that exposes macro-level flag interactions without hard pruning, and a high-dimensional Bayesian optimization backend that enables scalable coarse-to-fine search over hundreds of flags.

\looseness=-1
\item We conduct extensive experiments on the widely used compilers GCC and LLVM and the benchmark suites cBench and PolyBench. The results show that \lispa consistently outperforms state-of-the-art baselines. Additional analyses characterize the stability and cross-model robustness of the LLM analyzer, quantify the effect of warm-starting, and reveal high-order flag interactions discovered by \lispa.

\end{itemize}

\section{BACKGROUND AND MOTIVATION}
\begin{figure*}[t]
  \centering
  \includegraphics[width=\textwidth]{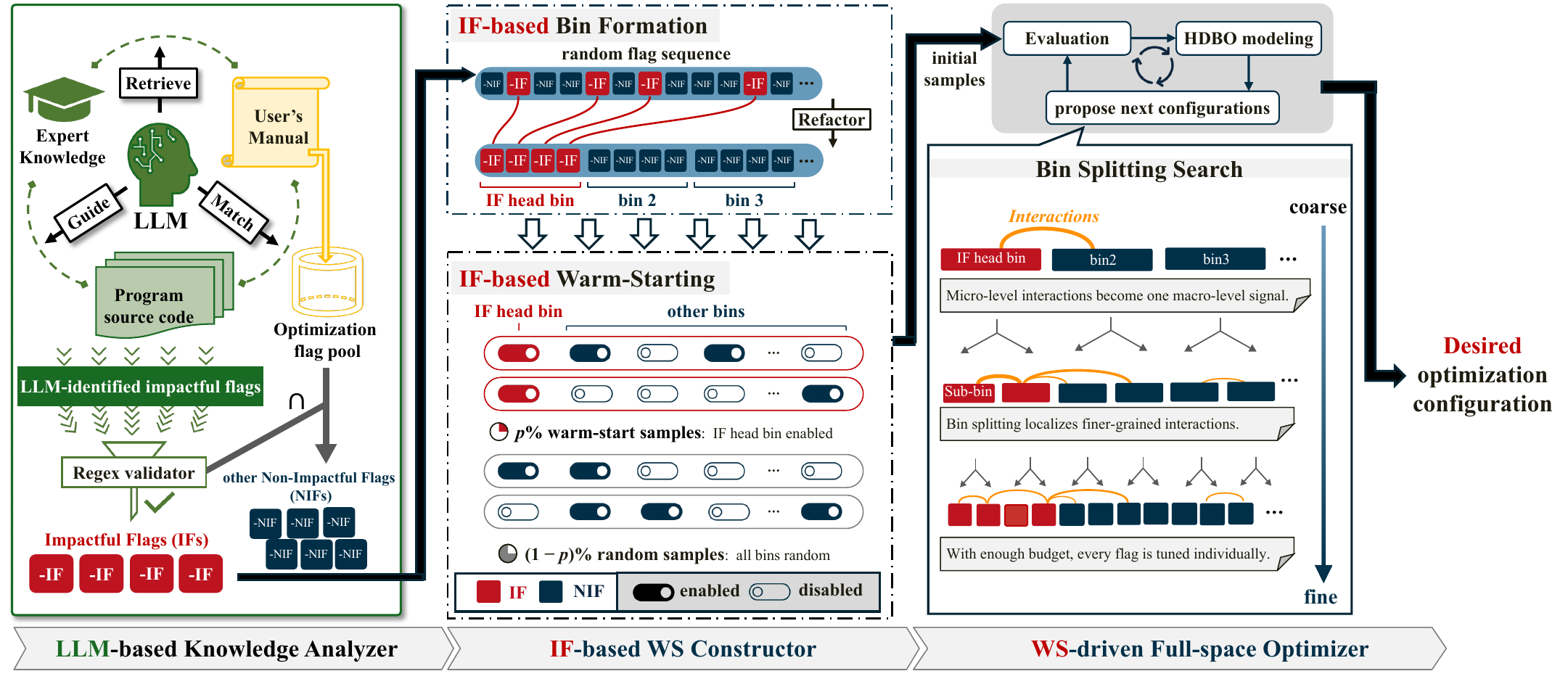}
  \caption{An Overview of \lispa.}
  \label{fig:overview}
\end{figure*}

\subsection{Challenges in Compiler Autotuning}
\label{sec:CA}

\looseness=-1
Modern compilers expose a large set of optimization flags $\mathcal{O}=\{o_1,o_2,\dots,o_m\}$, where each $o_i\in{\{0,1\}}$ indicates whether flag $i$ is disabled or enabled. A full assignment forms an \textit{optimization configuration}, represented as a binary vector. The $2^m$ possible configurations define the optimization space. Following prior CA work~\cite{chen2021efficient,zhu2023compiler,zhu2025pdcat}, we target flag selection, which aims to efficiently identify a \textit{desired optimization configuration} with near-optimal runtime performance under a limited search budget.

The core challenge is combinatorial explosion. Even $100$ flags already yield $2^{100}\approx1.27\times10^{30}$ possible configurations. Existing CA approaches~\cite{chen2021efficient,zhu2023compiler,zhu2025pdcat} therefore identify impactful flags and restrict optimization to a reduced subspace. As discussed in Sec.~\ref{sec:intro}, this \emph{prune-then-explore} design introduces the limitations that motivate \lispa.

\subsection{LLMs for Compiler Autotuning}
\label{sec:LLM part}

\looseness=-1
LLMs have recently shown strong capabilities across software engineering tasks such as code generation, fuzzing, and program repair~\cite{chen2021evaluating,roziere2023code,ye2021automated,deng2023large,xia2023automated,bouzenia2025repairagent,hou2024large}, owing to their grasp of code semantics. Their use in CA, however, remains largely unexplored. To the best of our knowledge, \lispa is the first to use LLMs for the flag-autotuning task: guided by carefully designed prompts, the LLM combines general compiler knowledge with program-specific code structure to reason about which flags are likely impactful.

\subsection{High-Dimensional Bayesian Optimization}
\label{sec:HDBO}

\looseness=-1
Bayesian optimization (BO) efficiently optimizes expensive black-box functions using a probabilistic surrogate (e.g., a Gaussian process~\cite{williams2006gaussian} or random forest~\cite{hutter2011sequential}) and an acquisition function (e.g., expected improvement)~\cite{mockus1998application, gonzalez2024survey,binois2022survey}. However, traditional BO methods become less effective in high-dimensional spaces, where the search space grows exponentially and may contain many local optima and large regions of uncertainty \cite{gonzalez2024survey,binois2022survey}. In such scenarios, fitting a reliable global surrogate model and escaping poor local regions become difficult.

Recent high-dimensional BO methods address this by avoiding full global modeling and instead performing local modeling in promising regions, or by projecting the original space into lower-dimensional ones. Among these, Bounce~\cite{papenmeier2023bounce} has demonstrated strong performance on a range of real-world high-dimensional problems and is versatile across continuous, discrete, binary, and categorical inputs.

\looseness=-1
Bounce optimizes over a sequence of low-dimensional subspaces built by a \textit{binning} mechanism. It partitions the $D$ input variables $\textbf{x}=[x_1,\dots,x_D]$ into $d<D$ bins and defines a $d$-dimensional representation $\textbf{z}=[z_1,\dots,z_d]$, where all variables in bin $i$ share the value $z_i$; optimization runs on $\textbf{z}$ and each point is mapped back to $\mathbb{R}^D$ for evaluation. Bounce starts from a small $d$ and progressively increases it (up to $D$), thereby capturing interactions between variables from coarse to fine.

In this paper, we leverage high-dimensional BO, in particular Bounce, to search over the full optimization space. However, directly applying a high-dimensional BO (HDBO) method to CA is not effective on its own: CA benefits substantially from structured prior knowledge such as compiler semantics, code structure, and program-specific optimization characteristics. The main challenge is therefore how to incorporate this domain knowledge into the optimization process. To address this, we propose an impactful-flag-based bin-formation and warm-starting strategy that uses the identified impactful flags to guide the search toward promising regions while preserving full-space exploration.

\section{PROPOSED METHOD}

\looseness=-1
As shown in Figure~\ref{fig:overview}, \lispa consists of three tightly coupled components. First, an \textit{LLM-based Knowledge Analyzer} infers potentially impactful flags by reasoning over compiler knowledge, official documentation, and structural features of the target program (Sec. \ref{sec:LLM-based Knowledge Analyzer}). Second, an \textit{Impactful-Flag-Based Warm-Starting Constructor} transforms the inferred impactful flags into a bin formation and generates informative initial warm-starting samples (Sec. \ref{sec:imp-flag-ws}). Third, a \textit{Warm-Starting-Driven Full-space Optimizer} builds on Bounce \cite{papenmeier2023bounce} to perform coarse-to-fine high-dimensional optimization over the entire flag space, exploiting the warm-starting samples for early acceleration without sacrificing later exploration (Sec. \ref{sec:WS-driven full-space Optimizer}).

\subsection{LLM-Based Knowledge Analyzer}
\label{sec:LLM-based Knowledge Analyzer}

To construct an effective LLM-based knowledge analyzer, we decompose impactful-flag inference into three reasoning stages: ``\textbf{reading}" for compiler-domain knowledge acquisition, ``\textbf{listening}" for program-specific requirement distillation, and ``\textbf{writing}" for comprehensive evidence integration and inference. This decomposition is motivated by the complexity of the task. A single long prompt must simultaneously reason about compiler-specific flag semantics, program structure, and their semantic correspondence, which can dilute attention and weaken reasoning~\cite{liu2024lost}. In contrast, our prompt-chaining pipeline assigns each stage a focused subtask and passes a structured artifact to the next stage. The reading stage extracts flag semantics from official compiler documentation, the listening stage analyzes the target program's optimization needs, and the writing stage matches the two sources of evidence to infer per-program impactful flags. A final deterministic ``\textbf{guarding}" step removes invalid flag names before optimization, guarding against LLM's hallucination. Each reasoning stage uses a tailored zero-shot prompt~\cite{Kojima2022LargeLM}, chain-of-thought (CoT) reasoning~\cite{wei2022chain}, and a purpose-specific decoding temperature. To fit the context window, each stage calls the LLM once per input chunk and takes the union of the chunk-level results. The left panel of Figure~\ref{fig:overview} shows how the analyzer transforms compiler documentation and program source code into the impactful-flag set. The full prompts are available in our public repository.

\paragraph{\textbf{Compiler-Domain Knowledge Acquisition}}
The analyzer first needs compiler-domain knowledge because whether a flag is relevant depends on what optimization behavior it controls. This stage therefore produces \texttt{Doc\_Analysis}, a structured summary of what each flag optimizes according to the official compiler documentation. To make this process tractable, we first generate a \emph{flag catalog} once per compiler by a separate LLM prompt with compiler-tuning instructions, retaining only flags whose dominant optimization effect matches the target optimization domain. The reading stage then links each cataloged flag to its official description and usage guidance, and proposes additional performance-relevant flags that the catalog may have missed. We use a low decoding temperature ($T = 0.3$) to reduce speculative generation. Notably, this whole end-to-end automatic process requires no manual effort and can be extended directly to new compilers or versions.

\paragraph{\textbf{Program-Customized Requirement Distillation}}
The usefulness of an optimization flag is program-dependent, since different programs expose different hot loops, memory-access patterns, arithmetic behavior, and control-flow structures. This stage therefore analyzes the target program's source code structure and produces \texttt{Program\_Analysis}, a structured summary of performance-critical structures, likely bottlenecks, and optimization opportunities. To fit the LLM context window, we split source files into context-bounded chunks, analyze each chunk independently, and aggregate the results. We use a higher decoding temperature ($T = 0.7$) to favor coverage, since this stage aims to enumerate plausible program-specific bottlenecks rather than filter them conservatively.

\paragraph{\textbf{Information Integration and Inference}}
A flag should be identified as an impactful flag only when a program-specific optimization need aligns with a documented flag effect. This stage therefore matches \texttt{Program\_Analysis}, which summarizes what the target program may need, against \texttt{Doc\_Analysis}, which describes what each flag can optimize. It outputs the final impactful-flag set by selecting a flag only when there is coherent evidence connecting a program-side need to a documentation-side effect. Because this matching is semantic rather than lexical, the prompt requires a structured rationale for each identified flag.

\paragraph{\textbf{Regex Validator}}
Since LLM outputs may contain hallucinated or misspelled flag names~\cite{huang2025survey}, the analyzer must ensure that its final suggestions are valid compiler options. The pipeline therefore ends with a deterministic regular-expression validator that intersects the identified flags with the tuned flag pool and discards all other names, whether misspelled, hallucinated or outside the pool, before optimization.

Overall, this pipeline improves impactful-flag identification in three ways. First, it keeps each LLM call focused on a narrow sub-problem rather than overloading a single prompt with all documentation analysis, program analysis, and evidence matching. Second, stages communicate through explicit artifacts, namely \texttt{Doc\_Analysis} and \texttt{Program\_Analysis}, which preserve relevant information without repeatedly passing raw context. Third, the validator prevents residual hallucinations from propagating to the optimizer by discarding unsupported flag names.
Empirically, replacing this pipeline with a single-call vanilla-CoT prompt (B+vp) lowers \lispa's 6000s speedup on 5 of 6 programs (Table~\ref{tab:Ablation-single}). The staged analyzer also remains stable across reruns and robust under alternative LLMs (Sec.~\ref{subsec:RQ3}).

\subsection{Impactful-Flag-Based Warm-Starting}
\label{sec:imp-flag-ws}

Having identified the impactful flags, the next challenge is to inject this prior knowledge into the subsequent optimization process (Sec.~\ref{sec:HDBO}). We propose an \emph{impactful-flag-based bin formation} and an \emph{impactful-flag-based warm-starting strategy} to guide the search toward promising regions while preserving full-space exploration. Conceptually, \lispa applies the LLM-derived impactful-flag set as a soft prior over both initialization and search representation. The warm-starting strategy is applied to only a fraction of the initial samples by enabling the inferred impactful flags, which could help accelerate early-stage search. The bin-formation strategy further injects the prior into Bounce's initial search representation by grouping the inferred impactful flags together. This lets the optimizer first evaluate their collective behavior at a coarse granularity, before later refinement separates the group to localize finer-grained effects. This soft prior is intentionally limited in scope: it specifies only which flags are likely to be impactful and their initial enable direction. It does not fix any flag value or remove any flag from the search space. As a result, \lispa can exploit the positive guidance of the prior for early optimization and interaction discovery, while still allowing inaccurate prior information to be revised during later full-space refinement.

\begin{figure}[htbp]
  \centering
  \includegraphics[width=0.8\linewidth]{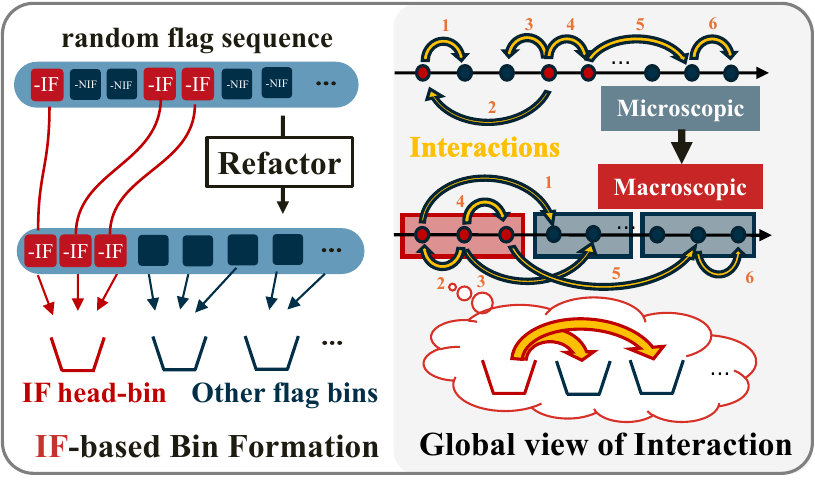}
  \caption{ Bin Formation and Its Motivation.}
  \vspace{-8pt}
  \label{fig:IFS}
\end{figure}

\looseness=-1
\paragraph{\textbf{Impactful-Flag-Based Bin Formation}}
As illustrated in Figure~\ref{fig:IFS}, \lispa starts from a randomly ordered flag sequence and moves all identified impactful flags to the front.
The sequence is then partitioned, in order, into $d_0 = \lceil D/w \rceil$ bins of $w$ flags each, except that the last bin may be smaller. The impactful flags thus occupy the first $\lceil N/w \rceil$ bins, which we call the \emph{impactful-flag head bins}. We set $w = 11$, the smallest width that keeps the initial search space of GCC within 15 dimensions ($\lceil 162/15 \rceil = 11$), the lower end of the range beyond which standard BO is known to degrade~\cite{wang2016bayesian}.
Flags within the same bin share a binary value, meaning they are enabled or disabled together. In subsequent optimization iterations, these bins are progressively refined into smaller sub-bins (i.e., increasing the number of bins), allowing the search to move from a coarse-grained representation to finer-grained assignments.

The rationale is to expose high-order interactions more effectively. Without this bin formation and refactoring, interacting flags may be scattered across distant positions in the flag sequence, making their joint effects difficult to observe under high dimensionality. By grouping the inferred impactful flags into head bins, \lispa converts dispersed micro-level effects into more observable macro-level signals. Flipping a head bin can induce structured performance changes, while subsequent bin splitting refines these coarse interaction patterns into smaller flag groups, enabling more precise identification of the flags responsible for performance changes. This design exposes interactions among impactful flags early and keeps interactions with seemingly non-impactful flags reachable throughout full-space search.

\looseness=-1
\paragraph{\textbf{Impactful-Flag-Based Warm-Starting}}
Based on the bin formation, \lispa constructs warm-starting samples with a simple rule: the impactful-flag head bins are set to $1$, while the remaining bins are assigned random values.
This rule assumes that enabling most impactful flags improves runtime performance, since the analyzer selects a flag only when its documented effect matches a program need. Thus, enabling the head bins gives the search a program-aware starting point. Sec.~\ref{sec:non-best} examines programs where this assumption fails.
At the same time, the remaining bins retain randomness, allowing the optimizer to explore interactions with other flags. This design provides two benefits. First, it helps Bounce visit promising regions earlier by initializing part of the search around flags that are likely to matter. Second, the prior remains soft: it applies only to the warm-started portion of the initial samples, and no flag is removed from the search space. Therefore, when the impactful set contains harmful flags or misses important ones, later bin refinement can still isolate and correct these cases through full-space search rather than permanently excluding any region.

\subsection{Warm-Starting-Driven Full-Space Optimizer}
\label{sec:WS-driven full-space Optimizer}

Unlike prior studies~\cite{chen2021efficient, zhu2023compiler, zhu2025pdcat} that commit to a reduced optimization space before search, \lispa keeps the full flag space searchable and uses Bounce~\cite{papenmeier2023bounce} as a multi-resolution optimizer. The key difference is that \lispa does not pass the LLM-identified flags to Bounce as a separate pre-processing result. Instead, it embeds them into Bounce's initial bin structure through impactful-flag-based bin formation and warm-starting (Sec.~\ref{sec:imp-flag-ws}). Concretely, the head bins expose their joint effects at a coarse level, interactions with the remaining flags remain observable through full-space bin assignments, and later bin splitting progressively localizes finer-grained effects among smaller flag groups. As illustrated in the right panel of Figure~\ref{fig:overview}, the search therefore evolves from an LLM-informed coarse representation to increasingly fine-grained flag configurations, rather than from a manually pruned subspace to local refinement.

To account for possible omissions or misclassifications in impactful-flag identification, \lispa applies warm-starting only to a fraction $p$ of the initial samples, while assigning the remaining fraction $1-p$ samples randomly. This keeps the prior soft: the warm-starting samples exploit the LLM-informed head bins, whereas the random samples preserve coverage of the broader search space. In our experiments, we set $p=25\%$ by default and study its effect in Sec.~\ref{sec:FlagNumber}.

\section{EXPERIMENTAL EVALUATION}

We evaluate \lispa through the following research questions:
\begin{itemize}
\item \textbf{RQ1}: How effective is \lispa compared with state-of-the-art CA approaches?
\item \textbf{RQ2}: How well does \lispa generalize across compilers and compiler versions?
\item \textbf{RQ3}: How do the LLM analyzer and the soft-prior design contribute to \lispa, and how stable and robust is the analyzer across reruns and across the choice of LLM?
\item \textbf{RQ4}: How close to the high-performing regions does the impactful-flag-based warm-starting strategy start the search?
\end{itemize}

\subsection{Datasets}
\label{sec:Dataset}

Following prior work \cite{zhu2023compiler, chen2021efficient, zhu2025pdcat}, we use GCC and LLVM as the target compilers, and cBench \cite{cbench2020} and PolyBench \cite{polybench2022} as the benchmark suites. Our main evaluation is conducted on GCC 12.2.0 using 30 programs from these benchmarks, while additional experiments on LLVM 18.1.8 and GCC 11.4.0 are used to evaluate the generalization ability of our method. We tune 162 GCC optimization flags and 113 LLVM pass entries from official documentation (both lists are in our public repository). The 30 programs include 20 from cBench and 10 from PolyBench, covering diverse application domains and program sizes, from about 200 lines of code to more than 20,000 source lines of code (\#SLOC). Table~\ref{tab:bench} summarizes the selected programs.

\begin{table}
    \fontsize{8.5}{9}\selectfont
    \setlength{\tabcolsep}{2.0pt}
    \caption{Basic Information of Subject Programs}
    \label{tab:bench}
    \begin{tabular}{l|l|c|l|l|c}
        \toprule
        \textbf{ID} & \textbf{Program} & \textbf{\#SLOC} & \textbf{ID} & \textbf{Program} & \textbf{\#SLOC}  \\
        \midrule
        C1  & automotive\_bitcount      &   954   & C11 & bzip2d                    & 7,200  \\
        C2  & automotive\_susan\_e      & 2,129   & C12 & consumer\_tiffdither      & 22,184\\
        C3  & automotive\_susan\_c      & 2,129   & C13 & consumer\_tiffmedian      & 22,756  \\
        C4  & automotive\_susan\_s      & 2,129   & C14 & security\_blowfish\_d     & 1,524  \\
        C5  & consumer\_tiff2rgba       & 22,321  & C15 & security\_blowfish\_e     & 1,524   \\
        C6  & consumer\_jpeg\_c         & 26,950  & C16 & telecom\_adpcm\_d         & 391   \\
        C7  & office\_rsynth            & 5,412   & C17 & automotive\_qsort1        & 245    \\
        C8  & security\_sha             & 297     & C18 & consumer\_lame            & 21,824 \\
        C9  & bzip2e                    & 7,200   & C19 & consumer\_mad             & 25,863   \\
        C10 & telecom\_adpcm\_c         & 389     & C20 & consumer\_tiff2bw         & 22,271 \\
        \midrule
        P1  & 2mm                       & 252     & P6  & correlation               & 248   \\
        P2  & 3mm                       & 267     & P7  & nussinov                  & 569     \\
        P3  & cholesky                  & 212     & P8  & symm                      & 231    \\
        P4  & jacobi-2d                 & 200     & P9  & heat-3d                   & 211  \\
        P5  & lu                        & 210     & P10 & covariance                & 218   \\
        \bottomrule
    \end{tabular}
    \vspace{-8pt}
\end{table}

\subsection{Compared Approaches}
\label{sec:SOTA}

We compare \lispa with state-of-the-art CA methods. Following \cite{zhu2023compiler, zhu2024compiler, chen2021efficient}, we include Random Iterative Optimization (\textbf{RIO}) \cite{chen2012deconstructing} as a representative search-based baseline, and two recent advanced methods, \textbf{CFSCA} \cite{zhu2023compiler} and \textbf{BOCA} \cite{chen2021efficient}. We also include \textbf{Bounce} \cite{papenmeier2023bounce}, since it can be adapted to CA and serves as a core optimization component of \lispa. We additionally include \textbf{PDCAT}~\cite{zhu2025pdcat}, a recent state-of-the-art CA method. Unlike \lispa and the other baselines, PDCAT is a transfer-learning-based approach that requires a previously collected dataset of optimization sequences and their measured performance, which we extend to our full 162-flag pool for a fair comparison. Furthermore, following these studies, we also use 2000/4000/6000s as three evaluation checkpoints, since different methods may require substantially different time per iteration. To reduce runtime noise, we follow~\cite{chen2021efficient} and measure each compile-and-run result five times per iteration, using the median value, and we repeat each experiment five times.

\begin{table*}[t]
    \centering
    \caption{Acceleration Performance over \texttt{-O3} for GCC 12.2.0.  Each cell is the best speedup over \texttt{-O3} reached by 2000s, 4000s, and 6000s of tuning, averaged over the five independent runs. \textbf{Bold}: highest value among all methods at that checkpoint (ties at three decimals broken on unrounded means). Asterisk: significantly better than every other method (one-sided Mann--Whitney U, $\alpha{=}0.05$). Shaded rows: our proposed method \lispa.}
    \vspace{-0.2cm}
    \label{tab:Dataresult4}
    \small
    \setlength{\tabcolsep}{1.0pt}
    \renewcommand{\arraystretch}{0.95}
    \begin{tabular}{@{}l c ccc c ccc c ccc c ccc c ccc@{}}
        \toprule
        \textbf{Method} & \textbf{ID} & 2000s & 4000s & 6000s & \textbf{ID} &
        2000s & 4000s & 6000s & \textbf{ID} & 2000s & 4000s & 6000s & \textbf{ID} &
        2000s & 4000s & 6000s & \textbf{ID} & 2000s & 4000s & 6000s \\
        \midrule

        \rowcolor{gray!20}
        \textbf{LISPA} &  \multirow{6}{*}{C1} & \textbf{1.031} & \textbf{1.040}$^*$ & \textbf{1.041} &  \multirow{6}{*}{C2} & \textbf{1.087}$^*$ & \textbf{1.093}$^*$ & \textbf{1.098}$^*$ &  \multirow{6}{*}{C3} & \textbf{1.025}$^*$ & \textbf{1.029}$^*$ & \textbf{1.032}$^*$ &  \multirow{6}{*}{C4} & \textbf{1.095} & \textbf{1.102} & \textbf{1.104} &  \multirow{6}{*}{C5} & 1.036 & 1.078 & 1.090 \\
        \textbf{PDCAT} &   & 1.023 & 1.027 & 1.029 &   & 1.036 & 1.043 & 1.045 &   & 0.996 & 1.000 & 1.003 &   & 1.031 & 1.034 & 1.037 &   & 1.020 & 1.024 & 1.028 \\
        \textbf{Bounce} &   & 1.000 & 1.010 & 1.011 &   & 1.059 & 1.070 & 1.073 &   & 0.999 & 1.003 & 1.004 &   & 1.053 & 1.055 & 1.056 &   & \textbf{1.074}$^*$ & \textbf{1.095} & \textbf{1.106}$^*$ \\
        \textbf{CFSCA} &   & 0.991 & 0.991 & 1.003 &   & 1.044 & 1.046 & 1.048 &   & 0.965 & 0.978 & 0.982 &   & 1.022 & 1.032 & 1.038 &   & 1.042 & 1.051 & 1.062 \\
        \textbf{BOCA} &   & 1.011 & 1.015 & 1.016 &   & 1.039 & 1.050 & 1.051 &   & 0.996 & 1.003 & 1.010 &   & 1.028 & 1.028 & 1.029 &   & 1.013 & 1.017 & 1.018 \\
        \textbf{RIO} &   & 1.012 & 1.016 & 1.017 &   & 1.036 & 1.037 & 1.040 &   & 1.000 & 1.003 & 1.003 &   & 1.027 & 1.027 & 1.028 &   & 1.013 & 1.015 & 1.016 \\
        \midrule
        \rowcolor{gray!20}
        \textbf{LISPA} &  \multirow{6}{*}{C6} & 0.990 & \textbf{1.009} & \textbf{1.015}$^*$ &  \multirow{6}{*}{C7} & \textbf{2.428}$^*$ & \textbf{2.597}$^*$ & \textbf{2.600}$^*$ &  \multirow{6}{*}{C8} & \textbf{1.866} & \textbf{1.884}$^*$ & \textbf{1.891}$^*$ &  \multirow{6}{*}{C9} & 0.998 & \textbf{1.019}$^*$ & \textbf{1.025}$^*$ &  \multirow{6}{*}{C10} & \textbf{1.432} & \textbf{1.439}$^*$ & \textbf{1.445}$^*$ \\
        \textbf{PDCAT} &   & 0.981 & 0.985 & 0.991 &   & 2.232 & 2.255 & 2.286 &   & 1.664 & 1.716 & 1.729 &   & 1.002 & 1.002 & 1.003 &   & 1.075 & 1.077 & 1.078 \\
        \textbf{Bounce} &   & 0.933 & 0.967 & 0.980 &   & 2.074 & 2.101 & 2.109 &   & 1.775 & 1.791 & 1.837 &   & 1.001 & 1.006 & 1.012 &   & 1.361 & 1.362 & 1.362 \\
        \textbf{CFSCA} &   & 0.923 & 0.926 & 0.929 &   & 2.082 & 2.113 & 2.275 &   & 1.844 & 1.852 & 1.852 &   & 0.987 & 0.994 & 0.995 &   & 1.320 & 1.339 & 1.370 \\
        \textbf{BOCA} &   & \textbf{0.996} & 1.005 & 1.005 &   & 2.032 & 2.061 & 2.069 &   & 1.007 & 1.008 & 1.010 &   & \textbf{1.007} & 1.009 & 1.010 &   & 1.010 & 1.011 & 1.012 \\
        \textbf{RIO} &   & 0.995 & 1.003 & 1.005 &   & 2.029 & 2.050 & 2.051 &   & 1.008 & 1.008 & 1.009 &   & 1.007 & 1.009 & 1.010 &   & 1.012 & 1.012 & 1.012 \\
        \midrule
        \rowcolor{gray!20}
        \textbf{LISPA} &  \multirow{6}{*}{C11} & \textbf{1.058} & \textbf{1.067} & \textbf{1.071} &  \multirow{6}{*}{C12} & 1.009 & \textbf{1.048}$^*$ & \textbf{1.067}$^*$ &  \multirow{6}{*}{C13} & 1.070 & \textbf{1.177}$^*$ & \textbf{1.186}$^*$ &  \multirow{6}{*}{C14} & \textbf{1.704} & \textbf{1.754}$^*$ & \textbf{1.759}$^*$ &  \multirow{6}{*}{C15} & 1.240 & \textbf{1.256} & \textbf{1.257} \\
        \textbf{PDCAT} &   & 1.033 & 1.040 & 1.040 &   & 0.993 & 0.996 & 0.997 &   & \textbf{1.108} & 1.131 & 1.147 &   & 1.653 & 1.674 & 1.684 &   & 1.231 & 1.234 & 1.246 \\
        \textbf{Bounce} &   & 1.048 & 1.062 & 1.069 &   & 0.986 & 1.015 & 1.020 &   & 1.019 & 1.091 & 1.110 &   & 1.641 & 1.686 & 1.690 &   & \textbf{1.240} & 1.253 & 1.254 \\
        \textbf{CFSCA} &   & 1.038 & 1.041 & 1.043 &   & 0.988 & 0.999 & 1.001 &   & 1.027 & 1.063 & 1.075 &   & 1.636 & 1.644 & 1.678 &   & 1.200 & 1.204 & 1.221 \\
        \textbf{BOCA} &   & 1.008 & 1.018 & 1.020 &   & 1.015 & 1.020 & 1.023 &   & 1.030 & 1.045 & 1.059 &   & 1.013 & 1.013 & 1.014 &   & 1.012 & 1.015 & 1.015 \\
        \textbf{RIO} &   & 1.014 & 1.017 & 1.017 &   & \textbf{1.016} & 1.020 & 1.022 &   & 1.021 & 1.049 & 1.050 &   & 1.012 & 1.013 & 1.013 &   & 1.015 & 1.015 & 1.015 \\
        \midrule
        \rowcolor{gray!20}
        \textbf{LISPA} &  \multirow{6}{*}{C16} & 1.231 & 1.237 & 1.245 &  \multirow{6}{*}{C17} & \textbf{1.042}$^*$ & \textbf{1.048}$^*$ & \textbf{1.053}$^*$ &  \multirow{6}{*}{C18} & 1.012 & \textbf{1.154} & \textbf{1.198} &  \multirow{6}{*}{C19} & 1.035 & \textbf{1.067} & \textbf{1.080}$^*$ &  \multirow{6}{*}{C20} & \textbf{1.100} & 1.121 & 1.135 \\
        \textbf{PDCAT} &   & 1.071 & 1.073 & 1.074 &   & 1.023 & 1.026 & 1.031 &   & 1.016 & 1.037 & 1.048 &   & \textbf{1.042} & 1.053 & 1.061 &   & 1.049 & 1.053 & 1.058 \\
        \textbf{Bounce} &   & \textbf{1.244} & \textbf{1.247} & \textbf{1.248} &   & 1.020 & 1.030 & 1.034 &   & 0.906 & 1.001 & 1.016 &   & 1.007 & 1.037 & 1.044 &   & 1.096 & \textbf{1.136} & \textbf{1.149} \\
        \textbf{CFSCA} &   & 1.107 & 1.130 & 1.196 &   & 0.988 & 1.018 & 1.031 &   & 0.890 & 0.893 & 0.929 &   & 1.028 & 1.032 & 1.041 &   & 1.076 & 1.081 & 1.082 \\
        \textbf{BOCA} &   & 1.004 & 1.005 & 1.006 &   & 1.032 & 1.034 & 1.040 &   & \textbf{1.113} & 1.146 & 1.191 &   & 1.012 & 1.021 & 1.025 &   & 1.041 & 1.042 & 1.044 \\
        \textbf{RIO} &   & 1.006 & 1.007 & 1.007 &   & 1.033 & 1.037 & 1.037 &   & 1.081 & 1.128 & 1.137 &   & 1.017 & 1.019 & 1.020 &   & 1.038 & 1.048 & 1.048 \\
        \midrule
        \rowcolor{gray!20}
        \textbf{LISPA} &  \multirow{6}{*}{P1} & \textbf{1.029} & \textbf{1.034}$^*$ & \textbf{1.037}$^*$ &  \multirow{6}{*}{P2} & 1.088 & 1.093 & 1.105 &  \multirow{6}{*}{P3} & 1.286 & \textbf{1.387} & \textbf{1.472}$^*$ &  \multirow{6}{*}{P4} & 1.038 & \textbf{1.068} & \textbf{1.088}$^*$ &  \multirow{6}{*}{P5} & 1.110 & 1.258 & 1.324 \\
        \textbf{PDCAT} &   & 1.018 & 1.019 & 1.020 &   & 1.093 & 1.098 & 1.098 &   & \textbf{1.355} & 1.355 & 1.392 &   & 1.018 & 1.020 & 1.021 &   & 1.136 & \textbf{1.295} & \textbf{1.333} \\
        \textbf{Bounce} &   & 0.987 & 0.989 & 0.991 &   & 0.972 & 0.984 & 1.006 &   & 1.295 & 1.296 & 1.320 &   & 0.939 & 0.948 & 0.950 &   & 1.098 & 1.128 & 1.178 \\
        \textbf{CFSCA} &   & 1.010 & 1.015 & 1.017 &   & 0.963 & 0.974 & 1.035 &   & 1.153 & 1.252 & 1.302 &   & 0.791 & 1.027 & 1.037 &   & 1.111 & 1.148 & 1.171 \\
        \textbf{BOCA} &   & 1.017 & 1.019 & 1.021 &   & 1.073 & 1.081 & 1.083 &   & 1.145 & 1.182 & 1.242 &   & 1.037 & 1.051 & 1.051 &   & \textbf{1.186} & 1.213 & 1.245 \\
        \textbf{RIO} &   & 1.023 & 1.024 & 1.025 &   & \textbf{1.096} & \textbf{1.107} & \textbf{1.112} &   & 1.152 & 1.236 & 1.237 &   & \textbf{1.046} & 1.056 & 1.057 &   & 1.101 & 1.188 & 1.203 \\
        \midrule
        \rowcolor{gray!20}
        \textbf{LISPA} &  \multirow{6}{*}{P6} & 1.446 & 1.483 & 1.491 &  \multirow{6}{*}{P7} & 1.204 & \textbf{1.219} & 1.238 &  \multirow{6}{*}{P8} & \textbf{1.109} & \textbf{1.115} & \textbf{1.117} &  \multirow{6}{*}{P9} & 1.068 & 1.075 & 1.078 &  \multirow{6}{*}{P10} & \textbf{1.483} & \textbf{1.522}$^*$ & \textbf{1.526} \\
        \textbf{PDCAT} &   & 1.419 & 1.430 & 1.445 &   & 1.148 & 1.171 & 1.176 &   & 1.067 & 1.070 & 1.070 &   & 1.023 & 1.023 & 1.029 &   & 1.425 & 1.427 & 1.440 \\
        \textbf{Bounce} &   & 1.321 & 1.335 & 1.367 &   & 1.184 & 1.211 & \textbf{1.248} &   & 1.082 & 1.092 & 1.093 &   & 0.940 & 0.968 & 0.969 &   & 1.329 & 1.362 & 1.372 \\
        \textbf{CFSCA} &   & 1.403 & 1.423 & 1.429 &   & 1.112 & 1.115 & 1.144 &   & 1.085 & 1.095 & 1.103 &   & 0.676 & 0.871 & 1.049 &   & 1.396 & 1.413 & 1.415 \\
        \textbf{BOCA} &   & \textbf{1.484} & \textbf{1.500} & \textbf{1.502} &   & 1.170 & 1.188 & 1.192 &   & 1.069 & 1.076 & 1.088 &   & 1.070 & \textbf{1.081} & \textbf{1.085} &   & 1.454 & 1.486 & 1.495 \\
        \textbf{RIO} &   & 1.390 & 1.397 & 1.413 &   & \textbf{1.209} & 1.210 & 1.218 &   & 1.062 & 1.085 & 1.085 &   & \textbf{1.071} & 1.078 & 1.084 &   & 1.410 & 1.428 & 1.443 \\
        \bottomrule
    \end{tabular}
    \vspace{-0.2cm}
\end{table*}

\subsection{Implementation and Measurement}
\label{sec:Implementation}

\paragraph{Implementation} To ensure reliable and reproducible evaluation, each experiment is conducted in a Docker container with two dedicated vCPUs on an Azure Standard\_D64lds\_v5 virtual machine (64 vCPUs, Intel Xeon Platinum 8573C). After each repetition, the container is restarted to reduce potential cache effects. The environment is based on Ubuntu 22.04. \lispa is implemented in Python 3.10 using PyTorch, GPyTorch, BoTorch and NumPy. For the LLM analyzer, we use GPT-4.1 (gpt-4.1-2025-04-14) via the OpenAI API. The baselines follow their public implementations and default settings.

\paragraph{Measurement} Following \cite{zhu2023compiler, zhu2024compiler, chen2021efficient}, we use \emph{speedup over \texttt{-O3}} as the evaluation metric. For each program, we compile one executable using the target optimization sequence and another using the default \texttt{-O3}, and execute both on the benchmark input. We compute speedup as the ratio between the execution time under \texttt{-O3} and that under the target configuration. A larger speedup indicates better performance while a value below 1 indicates worse performance than \texttt{-O3}.

\section{RESULTS AND ANALYSIS}

\subsection{RQ1: Overall Effectiveness}
\label{subsec:RQ1}

Table~\ref{tab:Dataresult4} reports the speedup of each method on 30 benchmark programs at three time checkpoints (2000s, 4000s, and 6000s), measured over the default \texttt{-O3} setting. The best result at each checkpoint is shown in bold,
and statistically significant wins (one-sided Mann–Whitney U test \cite{mcknight2010mann}, $\alpha = 0.05$, against every other method) are marked with an asterisk. Moreover, 22/34 of them remain significant after Benjamini–Hochberg correction \cite{benjamini1995controlling} with $q = 0.05$.

Overall, \lispa consistently improves over \texttt{-O3} on all 30 programs within the 6000s budget, achieving speedups from 1.015$\times$ to 2.600$\times$, with an average of 1.262$\times$. Notably, over one third of the programs obtain more than 20\% improvement over \texttt{-O3}, despite the strong optimization already provided by GCC 12.2.0. These results demonstrate the effectiveness of \lispa for high-dimensional CA on modern compilers. \lispa achieves the best speedup on 14, 23, and 22 of the 30 programs at the 2000s, 4000s and 6000s, respectively, while no baseline leads on more than 5. This suggests that \lispa already leads in the early stage, where warm-starting improves initial progress, and widens its lead in the later stage, where full-space high-dimensional optimization becomes increasingly important.

To further validate these improvements, we conduct one-sided Mann--Whitney U tests over the five independent runs for each program and checkpoint. At the 2000/4000/6000s checkpoints, \lispa significantly outperforms PDCAT on $17/26/27$ programs, respectively. \lispa also achieves significant wins over Bounce on $14/20/21$ programs, over CFSCA on $21/26/28$ programs, over BOCA on $17/23/26$ programs, and over RIO on $17/22/26$ programs. These conclusions hold after Benjamini-Hochberg correction~\cite{benjamini1995controlling} with $q=0.05$, retaining 94.3\% of the significant wins. The gains are also practically meaningful: among the significant wins at 6000s, $100\%$ have a \emph{large} Cliff's $\delta$ effect size~\cite{romano2006appropriate} (actually with five runs per method every significant win has $\delta \geq 0.68 > 0.474$), indicating strong stochastic dominance over the baseline, and $87.5\%$ also satisfy the stricter p-value $<0.01$ threshold.

\begin{figure}[htbp]
  \centering
  \vspace{-8pt}
  \includegraphics[width=01\linewidth]{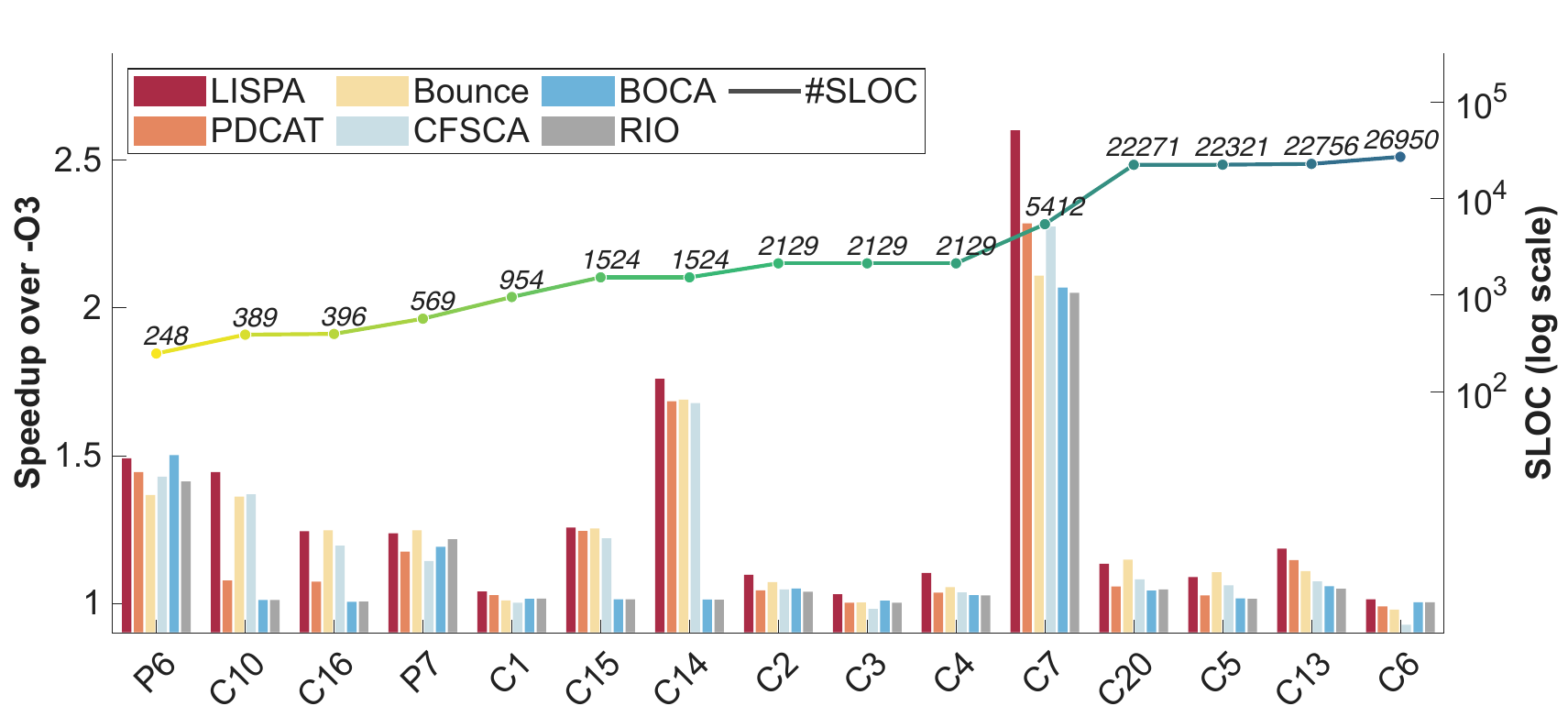}
  \caption{Speedup across programs of different \#SLOC.}
  \vspace{-8pt}
  \label{fig:histogram1}
\end{figure}

Figure~\ref{fig:histogram1} compares the 6000s speedup of all methods across the 15 representative programs ordered by \#SLOC, where Table~\ref{tab:Dataresult4} reports all 30 programs. \lispa maintains stronger performance than the baselines across programs of different sizes.

\rqbox{\textbf{RQ1 Key Findings.} \lispa achieves the highest mean speedup (\textbf{1.26$\times$}) and ranks best on \textbf{22/30} programs at 6000s, leading \emph{both} benchmark suites with statistically robust wins.}

\subsection{RQ2: Generalizability}
\label{subsec:RQ2}
\label{sec:Generalization}

To evaluate the generalizability of \lispa across compilers and compiler versions, we further test it on LLVM 18.1.8 with 113 passes and GCC 11.4.0 with the same 162-flag pool as GCC 12.2.0. We evaluate eight representative benchmark programs covering a broad range of \#SLOC. Since CFSCA~\cite{zhu2023compiler} is not directly applicable to LLVM, we replace it with its LLVM-compatible component, CompTuner~\cite{zhu2024compiler}, denoted as CompT. For \lispa, we only adapt the prompting context from GCC to LLVM. We do not include PDCAT in this study because it relies on historical optimization data, and the data used in its original setting are not directly applicable to GCC 11.4.0 or LLVM 18.1.8. In contrast, \lispa derives its per-program prior directly from compiler documentation and source code during tuning, allowing it to transfer to new compilers or compiler versions without collecting new training data.

\begin{table}[htbp]
    \centering
    \caption{Speedup over \texttt{-O3} for LLVM18}
    \label{tab:llvm18}
    \vspace{-0.2cm}
    \footnotesize
    \renewcommand{\arraystretch}{0.95}
    \setlength{\tabcolsep}{2pt}
    \begin{tabular}{l c ccc c ccc}
        \toprule
        \textbf{Method} & \textbf{ID} & 2,000s & 4,000s & 6,000s & \textbf{ID} &
        2,000s & 4,000s & 6,000s \\
        \midrule

        \rowcolor{gray!20}
        \textbf{LISPA} & \multirow{5}{*}{C3} & \textbf{1.022} & \textbf{1.028} & \textbf{1.030} & \multirow{5}{*}{C10} & \textbf{1.125} & \textbf{1.137} & \textbf{1.138} \\
        \textbf{Bounce} &  & 1.021 & 1.025 & 1.025 &  & 1.087 & 1.095 & 1.096 \\
        \textbf{CompT} &  & 1.010 & 1.013 & 1.016 &  & 1.048 & 1.048 & 1.048 \\
        \textbf{BOCA} &  & 1.011 & 1.013 & 1.015 &  & 1.045 & 1.048 & 1.048 \\
        \textbf{RIO} &  & 1.015 & 1.018 & 1.020 &  & 1.047 & 1.048 & 1.048 \\
        \midrule

        \rowcolor{gray!20}
        \textbf{LISPA} & \multirow{5}{*}{C14} & \textbf{1.078} & \textbf{1.080} & \textbf{1.081} & \multirow{5}{*}{C16} & 1.040 & 1.041 & 1.042 \\
        \textbf{Bounce} &  & 1.045 & 1.063 & 1.064 &  & 1.030 & 1.031 & 1.032 \\
        \textbf{CompT} &  & 1.019 & 1.047 & 1.063 &  & 1.042 & 1.043 & 1.043 \\
        \textbf{BOCA} &  & 1.062 & 1.077 & 1.078 &  & 1.031 & 1.032 & 1.032 \\
        \textbf{RIO} &  & 1.074 & 1.076 & 1.078 &  & \textbf{1.045} & \textbf{1.045} & \textbf{1.045} \\
        \midrule

        \rowcolor{gray!20}
        \textbf{LISPA} & \multirow{5}{*}{C17} & 1.061 & \textbf{1.066} & \textbf{1.070} & \multirow{5}{*}{P2} & 1.075 & 1.089 & 1.092 \\
        \textbf{Bounce} &  & \textbf{1.062} & 1.064 & 1.069 &  & 1.086 & 1.088 & 1.089 \\
        \textbf{CompT} &  & 1.052 & 1.055 & 1.058 &  & 1.103 & 1.105 & 1.109 \\
        \textbf{BOCA} &  & 1.047 & 1.054 & 1.059 &  & \textbf{1.108} & \textbf{1.108} & \textbf{1.112} \\
        \textbf{RIO} &  & 1.053 & 1.056 & 1.058 &  & 1.100 & 1.102 & 1.106 \\
        \midrule

        \rowcolor{gray!20}
        \textbf{LISPA} & \multirow{5}{*}{P6} & \textbf{1.377} & \textbf{1.390} & \textbf{1.393} & \multirow{5}{*}{P10} & \textbf{1.303} & 1.318 & \textbf{1.403} \\
        \textbf{Bounce} &  & 1.203 & 1.228 & 1.231 &  & 1.299 & \textbf{1.343} & 1.372 \\
        \textbf{CompT} &  & 1.271 & 1.281 & 1.299 &  & 1.271 & 1.292 & 1.297 \\
        \textbf{BOCA} &  & 1.327 & 1.346 & 1.347 &  & 1.294 & 1.319 & 1.330 \\
        \textbf{RIO} &  & 1.291 & 1.307 & 1.308 &  & 1.293 & 1.313 & 1.314 \\

        \bottomrule
    \end{tabular}
    \vspace{-4pt}
\end{table}

\looseness=-1
\begin{table}[htbp]
    \centering
    \caption{Speedup over \texttt{-O3} for GCC11}
    \label{tab:gcc11}
    \vspace{-0.2cm}
    \footnotesize
    \renewcommand{\arraystretch}{0.95}
    \setlength{\tabcolsep}{2pt}
    \begin{tabular}{l c ccc c ccc}
        \toprule
        \textbf{Method} & \textbf{ID} & 2,000s & 4,000s & 6,000s & \textbf{ID} &
        2,000s & 4,000s & 6,000s \\
        \midrule

        \rowcolor{gray!20}
        \textbf{LISPA} & \multirow{5}{*}{C3} & \textbf{1.031} & \textbf{1.037} & \textbf{1.038} & \multirow{5}{*}{C10} & \textbf{1.424} & \textbf{1.434} & \textbf{1.434} \\
        \textbf{Bounce} &  & 1.017 & 1.022 & 1.025 &  & 1.326 & 1.331 & 1.331 \\
        \textbf{CFSCA} &  & 0.983 & 0.998 & 1.010 &  & 1.342 & 1.391 & 1.391 \\
        \textbf{BOCA} &  & 1.023 & 1.036 & 1.036 &  & 1.013 & 1.014 & 1.015 \\
        \textbf{RIO} &  & 1.029 & 1.031 & 1.032 &  & 1.013 & 1.014 & 1.014 \\
        \midrule

        \rowcolor{gray!20}
        \textbf{LISPA} & \multirow{5}{*}{C14} & \textbf{1.786} & \textbf{1.816} & \textbf{1.825} & \multirow{5}{*}{C16} & \textbf{1.227} & \textbf{1.236} & \textbf{1.238} \\
        \textbf{Bounce} &  & 1.767 & 1.797 & 1.802 &  & 1.130 & 1.132 & 1.133 \\
        \textbf{CFSCA} &  & 1.722 & 1.729 & 1.751 &  & 1.076 & 1.135 & 1.216 \\
        \textbf{BOCA} &  & 1.175 & 1.175 & 1.176 &  & 1.005 & 1.005 & 1.006 \\
        \textbf{RIO} &  & 1.175 & 1.175 & 1.175 &  & 1.005 & 1.005 & 1.006 \\
        \midrule

        \rowcolor{gray!20}
        \textbf{LISPA} & \multirow{5}{*}{C17} & \textbf{1.020} & \textbf{1.026} & \textbf{1.037} & \multirow{5}{*}{P2} & \textbf{1.028} & \textbf{1.033} & \textbf{1.039} \\
        \textbf{Bounce} &  & 0.962 & 0.966 & 0.971 &  & 0.863 & 1.004 & 1.005 \\
        \textbf{CFSCA} &  & 0.918 & 0.925 & 0.979 &  & 0.889 & 0.894 & 0.986 \\
        \textbf{BOCA} &  & 1.015 & 1.016 & 1.017 &  & 1.026 & 1.033 & 1.035 \\
        \textbf{RIO} &  & 1.016 & 1.016 & 1.016 &  & 1.024 & 1.030 & 1.031 \\
        \midrule

        \rowcolor{gray!20}
        \textbf{LISPA} & \multirow{5}{*}{P6} & 1.423 & \textbf{1.470} & \textbf{1.479} & \multirow{5}{*}{P10} & 1.456 & \textbf{1.473} & \textbf{1.477} \\
        \textbf{Bounce} &  & 1.385 & 1.395 & 1.407 &  & 1.430 & 1.461 & 1.463 \\
        \textbf{CFSCA} &  & 1.394 & 1.400 & 1.409 &  & 1.305 & 1.313 & 1.319 \\
        \textbf{BOCA} &  & \textbf{1.453} & 1.456 & 1.459 &  & 1.432 & 1.437 & 1.442 \\
        \textbf{RIO} &  & 1.449 & 1.462 & 1.466 &  & \textbf{1.459} & 1.466 & 1.466 \\

        \bottomrule
    \end{tabular}
    \vspace{-4pt}
\end{table}

Table~\ref{tab:llvm18} shows that \lispa remains effective on LLVM 18.1.8, achieving the best performance on 6 of 8 programs at 6000s, which confirms that \lispa generalizes beyond GCC to another modern compiler.
Table~\ref{tab:gcc11} shows a similar trend on GCC 11.4.0, where \lispa achieves the best final speedup on all 8 programs.
On the same eight programs, \lispa reaches a comparable average speedup at 6000s under both versions (1.321× on GCC 11.4.0 vs. 1.332× on GCC 12.2.0), and it leads on more of them under the older version (8 vs. 5). Thus, \lispa's advantage carries over to an older compiler version.

\rqbox{\textbf{RQ2 Key Findings.} \lispa maintains its advantage on both LLVM 18.1.8 and GCC 11.4.0, demonstrating that it generalizes across compilers and compiler versions.}

\subsection{RQ3: LLM Analyzer and Soft-Prior Design}
\label{subsec:RQ3}

We next examine three questions about \lispa's design: how much the LLM analyzer contributes, whether the soft-prior full-space formulation is necessary, and whether the analyzer is stable and robust in practice. \lispa uses LLM-derived impactful flags as a \textit{soft prior} rather than as a hard subspace constraint. This design aims to guide early search with program-specific knowledge while keeping the full flag space searchable, so imperfect flag identification does not permanently exclude potentially useful regions or interactions.

To isolate these effects, we construct five hybrid variants, each combining or replacing one part of \lispa. For clarity, we name each variant after its base method (B for Bounce and CFS for CFSCA) and use vp to denote vanilla CoT prompt. The first two test the LLM analyzer in Sec.~\ref{sec:LLM-based Knowledge Analyzer}. \textbf{B+vp} replaces the three-stage analyzer with a single CoT prompt that receives the same compiler documentation and program source code, testing whether the staged prompt design is necessary. \textbf{B+cfs} replaces the LLM-derived impactful flags with corresponding flags identified by CFSCA while keeping the remaining optimizer design unchanged, testing the quality of the LLM analyzer in generating better program-specific impactful flags.
The other three variants test the soft-prior formulation. \textbf{CFS+llm} feeds impactful flags identified by \lispa's LLM analyzer into CFSCA's reduced-space search, testing whether high-quality impactful-flag identification remains sufficient under hard pruning.
\textbf{B+bin} groups the LLM-identified flags into the head bins without a warm-starting mechanism, isolating the representation component of the soft prior. \textbf{B+rand} uses random-flag head bins of the same size without forming the LLM-guided head bin, isolating the initialization component.

We evaluate these variants on six representative programs of diverse \#SLOC values. Table~\ref{tab:Ablation-single} reports their acceleration over \texttt{-O3}.
The results first confirm the contribution of the structured LLM analyzer. Across the six programs, \lispa achieves the highest mean speedup at 6000s ($1.50\times$). At 6000s, it outperforms B+cfs on all programs and B+vp on 5 of the 6 programs. This indicates that \lispa's staged analyzer provides a substantially stronger program-specific prior than either the single-prompt LLM baseline or the hand-built flag--structure source used by CFSCA.

\begin{table}[htbp]
\centering
    \caption{Speedup of Hybrid Approaches over \texttt{-O3}}
    \label{tab:Ablation-single}
    \footnotesize
    \setlength{\tabcolsep}{2pt}
    \renewcommand{\arraystretch}{0.9}
    \begin{tabular}{l c ccc c ccc}
        \toprule
        \textbf{Method} & \textbf{ID} & 2,000s & 4,000s & 6,000s & \textbf{ID} & 2,000s & 4,000s & 6,000s   \\
        \midrule
        \textbf{LISPA} &  \multirow{8}{*}{C3} & \textbf{1.025} & \textbf{1.029} & \textbf{1.032} &  \multirow{8}{*}{C7} & \textbf{2.428} & \textbf{2.597} & \textbf{2.600} \\
        \textbf{B+vp} &    & 1.020 & 1.024 & 1.025 &    & 2.148 & 2.164 & 2.168 \\
        \textbf{B+cfs} &    & 0.991 & 0.999 & 1.001 &    & 2.282 & 2.299 & 2.303 \\
        \textbf{Bounce} &    & 0.999 & 1.003 & 1.004 &    & 2.074 & 2.101 & 2.109 \\
        \textbf{B+bin} &    & 0.995 & 1.001 & 1.003 &    & 2.240 & 2.333 & 2.339 \\
        \textbf{B+rand} &    & 1.003 & 1.008 & 1.010 &    & 1.914 & 1.992 & 1.998 \\
        \textbf{CFS+llm} &    & 0.994 & 0.995 & 1.005 &    & 2.020 & 2.022 & 2.085 \\
        \textbf{CFSCA} &    & 0.965 & 0.978 & 0.982 &    & 2.082 & 2.113 & 2.275 \\
        \midrule
        \textbf{LISPA} &  \multirow{8}{*}{C16} & 1.231 & 1.237 & 1.245 &  \multirow{8}{*}{P2} & \textbf{1.088} & \textbf{1.093} & \textbf{1.105} \\
        \textbf{B+vp} &    & 1.239 & 1.245 & \textbf{1.249} &    & 1.029 & 1.062 & 1.064 \\
        \textbf{B+cfs} &    & 1.233 & 1.238 & 1.238 &    & 1.021 & 1.029 & 1.044 \\
        \textbf{Bounce} &    & \textbf{1.244} & \textbf{1.247} & 1.248 &    & 0.972 & 0.984 & 1.006 \\
        \textbf{B+bin} &    & 1.225 & 1.230 & 1.231 &    & 1.014 & 1.037 & 1.042 \\
        \textbf{B+rand} &    & 1.156 & 1.165 & 1.167 &    & 1.074 & 1.088 & 1.091 \\
        \textbf{CFS+llm} &    & 1.142 & 1.180 & 1.215 &    & 0.985 & 1.056 & 1.077 \\
        \textbf{CFSCA} &    & 1.107 & 1.130 & 1.196 &    & 0.963 & 0.974 & 1.035 \\
        \midrule
        \textbf{LISPA} &  \multirow{8}{*}{P6} & 1.446 & \textbf{1.483} & \textbf{1.491} &  \multirow{8}{*}{P10} & \textbf{1.483} & \textbf{1.522} & \textbf{1.526} \\
        \textbf{B+vp} &    & 1.412 & 1.445 & 1.449 &    & 1.426 & 1.438 & 1.454 \\
        \textbf{B+cfs} &    & 1.441 & 1.457 & 1.460 &    & 1.411 & 1.418 & 1.431 \\
        \textbf{Bounce} &    & 1.321 & 1.335 & 1.367 &    & 1.329 & 1.362 & 1.372 \\
        \textbf{B+bin} &    & \textbf{1.456} & 1.468 & 1.470 &    & 1.444 & 1.451 & 1.459 \\
        \textbf{B+rand} &    & 1.441 & 1.462 & 1.472 &    & 1.433 & 1.447 & 1.454 \\
        \textbf{CFS+llm} &    & 1.400 & 1.413 & 1.413 &    & 1.387 & 1.392 & 1.392 \\
        \textbf{CFSCA} &    & 1.403 & 1.423 & 1.429 &    & 1.396 & 1.413 & 1.415 \\
        \bottomrule
    \end{tabular}
    \vspace{-6pt}
\end{table}

The comparison with CFS+llm further shows that high-quality impactful-flag identification must be coupled with full-space soft-prior search. CFS+llm uses the same LLM-identified flags as \lispa, but applies them as a hard reduced subspace within CFSCA. According to Table~\ref{tab:Ablation-single}, CFS+llm outperforms CFSCA on half of the six selected programs but still consistently loses to \lispa on all six. This gap shows that the benefit of \lispa does not come only from better flag selection. It also comes from using the identified flags as a soft prior over the full space, allowing the search to preserve potentially useful regions and interactions that hard pruning may exclude.

Finally, B+bin and B+rand show that the two ingredients of the soft prior must be coupled to achieve the best improvement. B+bin keeps the LLM-guided head bins but drops warm-starting, and reaches $1.42\times$ on average, outperforming Bounce on 4 of the 6 programs. B+rand keeps warm-starting but fills head bins of the same size with random flags, and reaches only $1.37\times$. Both remain below \lispa's $1.50\times$. Thus, neither the LLM-guided head bins without warm-starting nor warm-starting without LLM-identified flags explains the total improvement. \lispa's gain comes from their combination: the LLM-identified flags are grouped into the head bins and softly warm-started together, while the full flag space remains searchable.

\begin{table}[htbp]
\centering
\caption{Stability of the LLM Analyzer}
\label{tab:stability}
\small
\setlength{\tabcolsep}{5pt}
\renewcommand{\arraystretch}{1.0}
\begin{tabular}{lc}
\toprule
Stability metric & Value \\
\midrule
Similarity of IFs across reruns (Jaccard) & $0.72$ \\
Speedup variance: analyzer / BO search & $18\%$ / $82\%$ \\
Median per-program ICC (analyzer) & $0.06$ \\
\bottomrule
\end{tabular}
\vspace{-6pt}
\end{table}

Because the LLM analyzer is \emph{stochastic}, we examine how much its impactful flags vary across reruns and how this variation affects \lispa's downstream performance. Across reruns, the inferred impactful-flag sets remain substantially consistent, with a mean pairwise Jaccard similarity of $0.72$,
far above the $0.23$ obtained from randomly generated flag sets of the same sizes.
This variation also has limited impact on the final optimization outcome. The variance decomposition in Table~\ref{tab:stability} shows that analyzer reruns account for only $18\%$ of the total performance variance, while the remaining $82\%$ is attributable to the ordinary stochasticity of the BO search. Per program, the analyzer run explains even less (median intra-class correlation, i.e., ICC = 0.06). Thus, the choice of analyzer run matters less than the optimizer's own stochasticity, and a single run, as used in all our experiments, is sufficient in practice.

We also examine robustness to the choice of LLM, since strong dependence on a single model would limit practical deployment. Rerunning the analyzer with GPT-4o and DeepSeek-V4-Pro (thinking disabled) produces impactful-flag sets that substantially overlap with those from GPT-4.1, with precisions of $78\%$ and $74\%$, respectively, against the GPT-4.1 sets.
The downstream mean speedups are $1.40\times$, $1.37\times$, and $1.30\times$ for GPT-4.1, GPT-4o, and DeepSeek-V4-Pro, respectively. These results indicate that LISPA does not critically depend on a single LLM, although the choice of model affects the magnitude of the gain. Notably, DeepSeek-V4-Pro costs roughly an order of magnitude less than GPT-4.1 ($\approx \$1.13$ per program). In practice, users can therefore select the LLM backbone for \lispa based on their preferred trade-off between cost and effectiveness.

\rqbox{\textbf{RQ3 Key Findings.} \lispa's performance depends on both parts of its design: high-quality LLM-derived impactful flags and a soft-prior full-space search that keeps all flags searchable and preserves their interactions. The analyzer is also stable across reruns, robust to the choice of LLM, and inexpensive enough for practical use.}

\subsection{RQ4: Warm-Starting Strategy}
\label{subsec:RQ4}
\begin{figure}[t]
  \centering
    \includegraphics[width=1\linewidth]{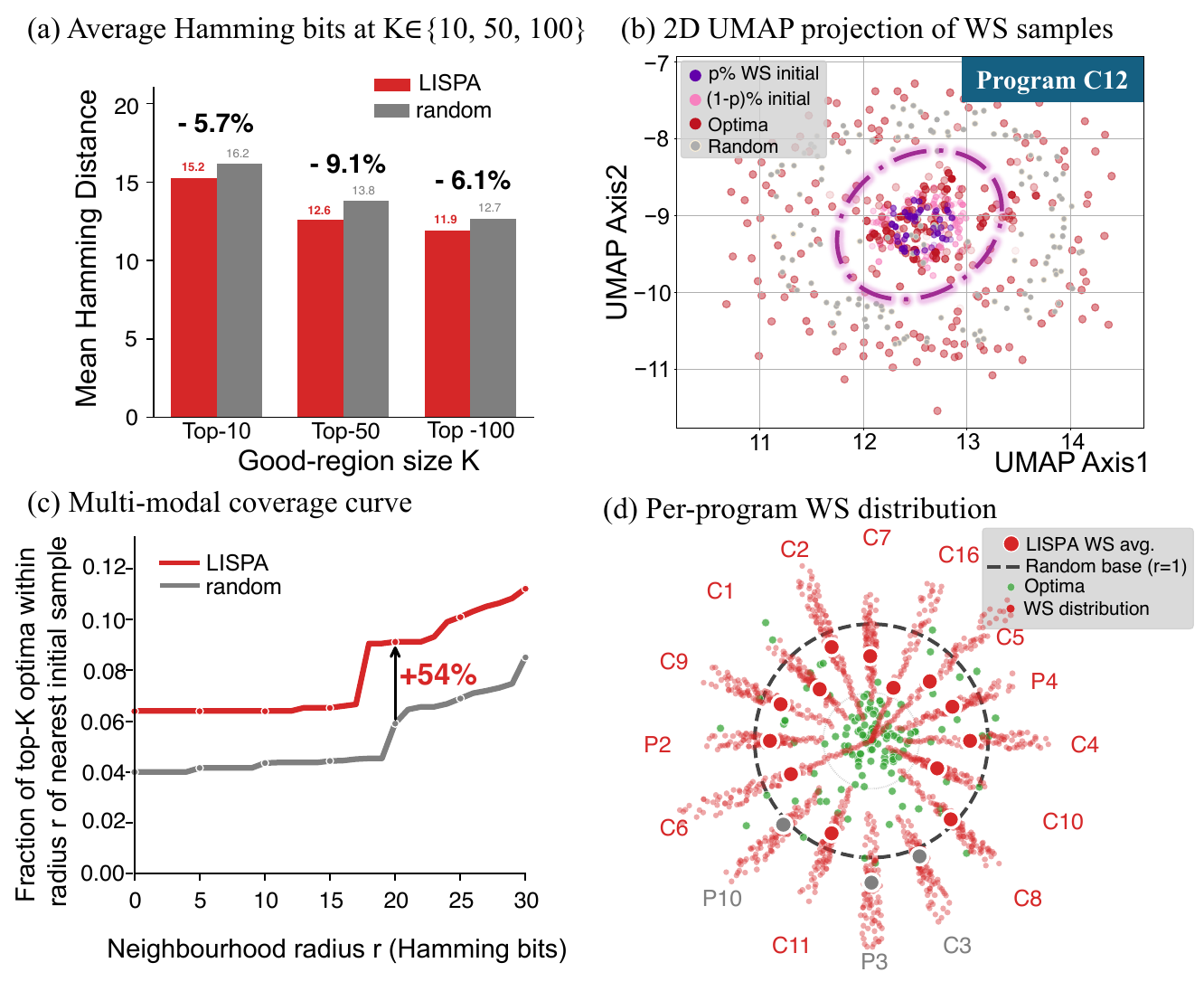}
    \caption{Warm-starting vs.\ random initialization. (a)~Mean min-Hamming distance to the top-$K$ good region. (b)~2-D UMAP of C12 (grey $=$ random). (c)~Coverage-radius curve. (d)~Cluster-based per-program distribution.}
    \label{fig:RQ4}
    \vspace{-8pt}
\end{figure}

Table~\ref{tab:Ablation-single} already shows what warm-starting adds to final performance. We next examine why, testing whether \lispa's warm-starting sequences lie close to the high-performing regions.
Since the true high-performing region in the 162-flag space is unknown, we use each program's \emph{top-$K$ measured configurations} as an empirical proxy. We then compare \lispa's warm-starting initial configurations with the random initial configurations used by plain Bounce. Figure~\ref{fig:RQ4} reports four complementary views of this comparison.

\emph{(a) Closeness.} Warm-starting samples are $5.7-9.1\%$ closer to the good region than random.
\emph{(b) Structure.} Taking C12 as one example, \lispa's initial samples (purple and pink) concentrate on the high-performing region (dark-red dots), while the random gray dots scatter across the whole space.
\emph{(c) Coverage.} The WS coverage-radius curve dominates the random curve at every radius: at radius $20$, a $54\%$ larger fraction of the top-K configurations lies within reach of an initial sample.
\emph{(d) Cluster reach.} Aggregated over HDBSCAN~\cite{campello2013density} clusters, WS scores $0.259$ vs.\ $0.220$ on Density/Coverage~\cite{naeem2020reliable} ($+17.7\%$) and sits closer on over 80$\%$ programs.
Thus warm-starting does not merely land near a single average optimum. It spreads \lispa's initial sequences so they cover more of these separate high-performing clusters, which Bounce's coarse-to-fine refinement then exploits.

Finally, because \lispa uses impactful flags only as a soft prior and never removes any flag from the search space, it remains robust when warm-starting provides limited initial advantage.
The non-warm-started initial configurations preserve broader coverage, and Bounce's later full-space refinement can revisit regions that the warm start initially misses. In contrast, a hard-pruning method may permanently exclude such regions before optimization begins.

\rqbox{\textbf{RQ4 Key Findings.} \lispa's warm-started optimization sequences are closer to the high-performing regions and cover more of them than random initialization.}

\section{DISCUSSION}

\subsection{Case Study on Flags and Interactions}
\label{subsec:case}

\looseness=-1
To understand how \lispa exploits impactful flags and their interactions, we perform SHAP-based post-processing and controlled case studies. Due to space limitations, we present one representative example, \texttt{security\_sha} (C8). For readability, we abbreviate \texttt{-ftree-loop-vectorize}, \texttt{-ftree-ch}, and \texttt{-fprefetch-loop-arrays} as \textsc{Vec}, \textsc{Ch}, and \textsc{Pref}, respectively.

\begin{figure}[htbp]
  \centering
    \includegraphics[width=0.9\linewidth]{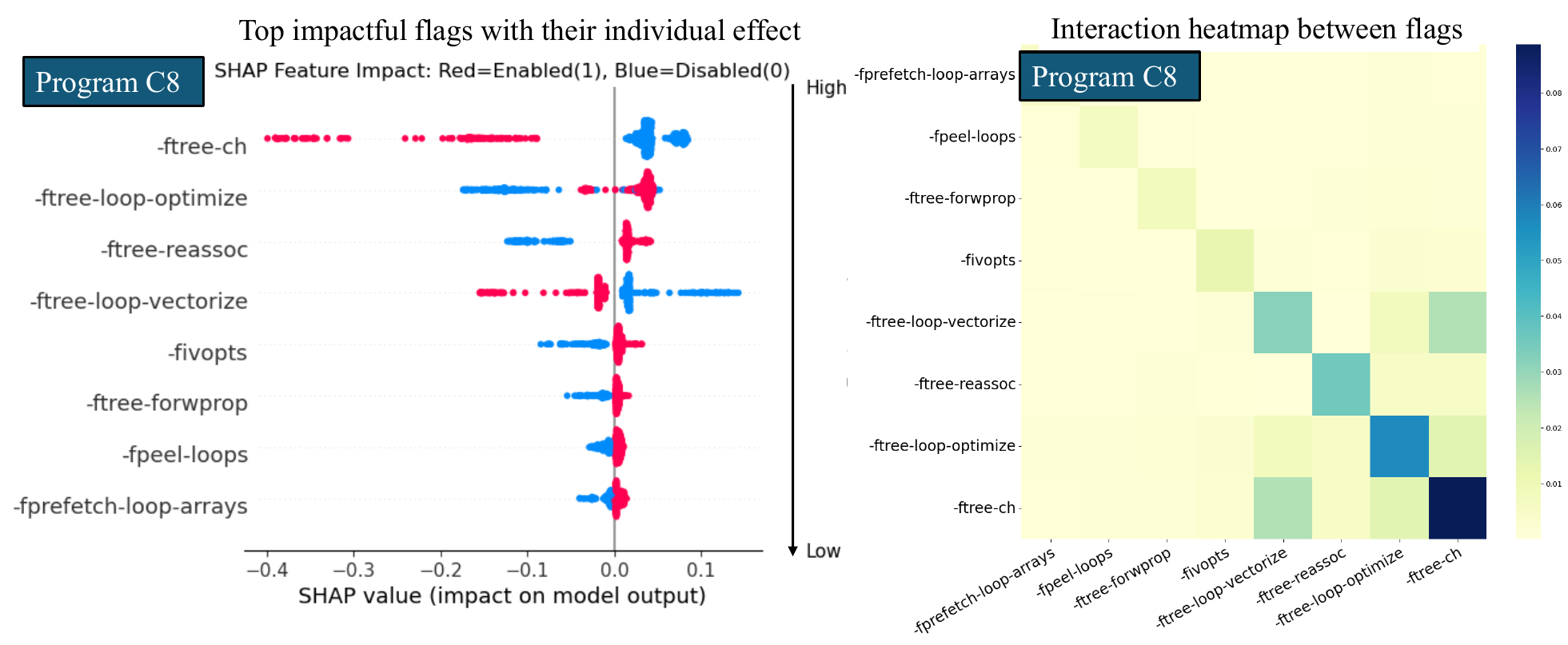}
    \caption{SHAP analysis on \texttt{security\_sha}: individual flag effects (left) and pairwise interaction strength (right).}
    \label{fig:case-study}
    \vspace{-8pt}
\end{figure}

During autotuning, \lispa collects thousands of labeled configurations, which we analyze using SHAP~\cite{lundberg2017unified}. Figure~\ref{fig:case-study} shows three observations. First, individual effects are concentrated in a small subset of flags, while many flags have limited standalone impact. Second, strong interactions are also concentrated around a few key flags, including \textsc{Ch} and loop-optimization flags. Third, an impactful flag is not necessarily beneficial when enabled. In this case, both \textsc{Ch} and \textsc{Vec} exhibit strong negative effects.

Controlled ablations from the \texttt{-O2} baseline with selected flag changes are consistent with these SHAP observations. Disabling \textsc{Vec} gives the largest single-flag gain. More importantly, \textsc{Vec} and \textsc{Pref} interact: \textsc{Vec}-off with \textsc{Pref}-on outperforms either change alone, although \textsc{Pref} has little standalone effect. At the combination level, simply stacking favorable single-flag choices is not optimal. Removing some flags from the full chain can further improve speedup, and the most stable combination disables \textsc{Vec} and \textsc{Ch} while enabling loop optimization and reassociation. These results suggest that some optimizations are beneficial only under compatible surrounding flag choices, which \lispa can discover through full-space refinement rather than by merely accumulating enabled flags.

Overall, this case study illustrates how \lispa identifies both important individual flags and interactions that depend on the surrounding flag context. It also shows the soft-prior mechanism in action: impactful flags provide an initial warm-starting prior rather than a hard commitment. Thus, negatively acting flags such as \textsc{Vec} can be disabled during coarse-to-fine refinement, while interactions with less obvious flags such as \textsc{Pref} remain reachable in the full search space.

\subsection{Warm-Start Sensitivity}
\label{sec:non-best}

\lispa does not always show an advantage immediately after the warm-starting stage. In the worst cases, none of the warm-start configurations outperforms the standard \texttt{-O3} setting (e.g., C6 and C9). One possible reason is that \emph{impactful} does not always mean \emph{beneficial when enabled}. Under \lispa's warm-starting strategy, all LLM-identified impactful flags are enabled in the warm-start samples, assuming that these flags are beneficial when switched on. Although this assumption holds for most programs, some impactful flags perform better when disabled. Figure~\ref{fig:case-study} illustrates this for C8, where \textsc{Ch} and \textsc{Vec} have positive SHAP effects when disabled. When several such flags dominate a program, the all-impactful-flags-enabled warm start may begin in a poor region.
The soft-prior design and iterative bin refinement can mitigate this during subsequent optimization. Only a fraction $p$ of the initial samples use the warm start, and once the head bins are split, each impactful flag can take its own enable/disable state. Indeed, \lispa is still below \texttt{-O3} on C6 and C9 by 2000s ($0.990\times$ and $0.998\times$, Table \ref{tab:Dataresult4}), yet later refinement corrects the initial direction and LISPA ranks best on both at 6000s.
This suggests a natural extension: letting the analyzer predict not only which flags are impactful, but also their preferred enable/disable states, which we leave for future work.

\subsection{Influence of Flags and Parameters}
\label{sec:FlagNumber}

\looseness=-1
We study how the flag pool affects each method, re-running three representative programs with BOCA's 86-flag pool~\cite{chen2021efficient} (designed for GCC 8.3.1) and it shows that the reduced flag pool would degrade all methods' optimization performance in every case. One possible reason is that reduced flag pool omits highly influential flags in modern GCC, e.g., \verb|-faggressive-loop-optimizations| (loop transformations), \verb|-ffast-math| (numerical efficiency), and \verb|-fipa-pta|. This highlights the value of a comprehensive flag pool and of updating domain knowledge as compilers evolve: \lispa's full-space optimizer and automated LLM analyzer support both.
For the warm-starting fraction $p$ (Sec.~\ref{sec:imp-flag-ws}), varying $p\in\{25,50,75,100\}\%$ on four programs shows that 25\% is not always optimal: it suffices for simpler programs, while 50–75\% improves convergence on complex programs. The choice of $p$ is not a contribution of this paper: we set p = 25\% to favor exploration in the initial samples. These results indicate that tuning $p$ per program can further improve \lispa, which we leave to future work.

\subsection{LLM Analyzer Cost}
\label{sec:llm-cost}
The analyzer is a one-off step executed once per program before optimization and reused across repetitions and budgets. With GPT-4.1 it costs \$1.13 ($\approx$ 346K tokens) per program on average: \$0.11 ($\approx$ 33K tokens) for programs below 1K \#SLOC, \$0.61 ($\approx$ 184K tokens) for 1--10K \#SLOC, and \$3.65 ($\approx$ 1.12M tokens) for programs above 15K \#SLOC, with median analysis times of 58s, 321s, and 2505s, respectively.
For a conservative end-to-end comparison, we nevertheless charge the full analyzer wall-clock time to every \lispa run ($t_{\mathrm{search}} = t_{\mathrm{total}} - t_{\mathrm{LLM}}$ in the Table~\ref{tab:Dataresult4} logs), while the baselines keep their full budget. Under this accounting \lispa remains best on $19/30$ programs at 6000s (vs. $22/30$ without the charge), $18/30$ at 4000s (vs. $23/30$), and $12/30$ at 2000s (vs. $14/30$). Thus, \lispa's outperformance does not rest on a free analyzer: charged in full, it still ranks best on more programs than any baseline at every checkpoint.

\subsection{Full-Space Search Granularity}
\label{sec:granularity}

\lispa keeps every flag in the search, but flags in the same bin share one value until refinement separates them. Importantly, full-space search refers to full coverage of all flags throughout the optimization process, with progressively refined search granularity, rather than requiring each flag to be independently tunable at every stage. Beyond this property, we examine how finely \lispa can refine its search granularity in practice. In the GCC 12.2.0 optimization traces, \lispa starts from 15 bins ($\approx 11$ flags per bin) and refines to 48 bins on average at 2000s ($\approx 3.4$ flags/bin), 100 at 4000s ($\approx 1.6$), and 126 at 6000s ($\approx 1.3$). At 6000s, 94\% of the runs reach $\le 3$ flags per bin and 47\% reach the full 162-bin representation in which every flag is tuned individually. These results demonstrate that, although independent flag-level tuning is not a prerequisite for full-space search, \lispa achieves fine-grained optimization within the available budget.

\subsection{Threats to Validity}

Internal validity concerns implementation and reproducibility. We mitigate this threat by using publicly available implementations with recommended settings, validating reproduced results, and releasing a unified codebase with the raw logs for reproduction. The LLM analysis is a one-time offline step reused across repetitions and budgets, so its cost is reported separately from the search budget. Sec.~\ref{sec:llm-cost} further quantifies the analyzer cost and provides a budget-inclusive comparison.
External validity concerns compilers, benchmarks, and platforms. We evaluate GCC 12.2.0 on 30 cBench/PolyBench programs and further validate on LLVM 18.1.8 and GCC 11.4.0, all on a standard x86 Azure VM.
For LLM-based methods, public benchmarks may raise contamination concerns. We reduce this risk by grounding the analyzer in source code chunks rather than benchmark identity, and by showing consistent flag selections across different LLMs. Moreover, memorized flag lists alone cannot explain the gains, since CFS+llm loses to \lispa on all six programs despite using the same LLM-identified flags. Conclusion validity concerns sample sufficiency and runtime instability. We use 30 diverse programs and report five independent runs, each the median of five measurements.

\section{RELATED WORK}

Compiler autotuning aims to optimize compiler options for improving program performance. It broadly includes flag selection, which chooses optimization options~\cite{zhu2023compiler, chen2021efficient,zhu2025pdcat}, and phase ordering, which determines their execution order~\cite{kulkarni2012mitigating,ashouri2017micomp,pan2025synergy}. Following prior flag-selection work~\cite{zhu2023compiler,chen2021efficient,zhu2025pdcat}, this paper focuses on flag selection rather than phase ordering.

Early flag-selection methods explored the optimization space using search-based techniques, including random search~\cite{chen2012deconstructing}, genetic algorithms~\cite{hoste2008cole,garciarena2016evolutionary}, and reinforcement learning~\cite{coons2008feature}. Later studies introduced predictive models to reduce the cost of repeated compilation and execution~\cite{ashouri2014bayesian,agakov2006using,park2013predictive}. However, these methods increasingly suffer from the curse of dimensionality as the number of tunable flags grows.

Recent approaches improve scalability through a \emph{prune-then-explore} strategy: they first identify impactful flags and then restrict optimization to the induced subspace. BOCA~\cite{chen2021efficient} identifies impactful flags during Bayesian optimization using a random-forest importance ranker. CFSCA~\cite{zhu2023compiler} incorporates expert-defined flag--structure correspondences for program-specific flag selection. PDCAT~\cite{zhu2025pdcat} constructs a reduced search space by extracting flag-dependency constraints from compiler documentation through rule-based pattern matching, and further prioritizes higher-preference flags during search. It also pre-trains a Bayesian model on historical optimization data to initialize the search for new programs, making it closer to a transfer-learning-based approach. \lispa is related to this line of work, but differs in how impactful-flag knowledge is used. Instead of turning such knowledge into a hard pruning constraint, \lispa treats it as an \emph{interaction-preserving soft prior} over the full search space. This allows \lispa to preserve full-space exploration, remain robust to imperfect prior knowledge, and capture interactions involving flags that reduced-subspace methods may exclude. Unlike PDCAT's transfer-learning setting, \lispa is training-free and derives its per-program prior directly from compiler documentation and target source code during tuning.

\section{CONCLUSION}

This paper presented \lispa, an LLM-informed soft-prior framework for compiler flag autotuning. \lispa reformulates impactful-flag knowledge from a hard pruning constraint into a soft prior for full-space high-dimensional optimization. Through a three-stage LLM analyzer, impactful-flag-based bin formation and warm-starting, and a high-dimensional Bayesian optimization backend, \lispa guides early search toward program-relevant regions while keeping all flags searchable. Experiments on GCC 12.2.0, GCC 11.4.0, and LLVM 18.1.8 across cBench and PolyBench show that \lispa consistently outperforms state-of-the-art baselines and generalizes across compilers and versions. Ablations, visual analyses, and case studies further show that \lispa's gains come from coupling high-quality LLM-derived prior knowledge with full-space search, enabling it to capture both impactful flags and their interactions.

\textbf{Data Availability}: Our source code,  the raw logs behind Tables II–IV, and the analyzer outputs are publicly available at: \url{https://github.com/HenryYe36/LISPA}

\bibliographystyle{IEEEtran}
\bibliography{reference}

\end{document}